\documentclass[journal]{IEEEtran}
\usepackage{graphicx}
\usepackage{amsmath}
\usepackage{cite}
\usepackage[hidelinks]{hyperref}
\AtBeginDocument{}
\title{Multiplexed readout of MAS CCD with pixel time independent of the number of amplifiers}

\author{Claudio R. Chavez, Guillermo Fernandez Moroni, Agustin J. Lapi, Miqueas E. Gamero, Fabricio Alcalde Bessia, Fernando Chierchie, Juan Estrada, Davide Braga, and Miguel Sofo Haro%
\thanks{C. R. Chavez is with the Departamento de Ingenier\'ia El\'ectrica y de Computadoras (DIEC), Universidad Nacional del Sur, Bah\'ia Blanca, Argentina, and with the Fermi National Accelerator Laboratory, Batavia, IL, USA.}%
\thanks{G. Fernandez Moroni and J. Estrada are with the Fermi National Accelerator Laboratory, Batavia, IL, USA, and with the Department of Astronomy and Astrophysics, University of Chicago, Chicago, IL, USA.}%
\thanks{D. Braga is with the Fermi National Accelerator Laboratory, Batavia, IL, USA.}%
\thanks{A. J. Lapi is with the Department of Astronomy and Astrophysics, University of Chicago, Chicago, IL, USA, with the Instituto de Investigaciones en Ingenier\'ia El\'ectrica ``Alfredo Desages'' (IIIE), CONICET-UNS, Bahia Blanca, Argentina, and with the Fermi National Accelerator Laboratory, Batavia, IL, USA.}%
\thanks{M. E. Gamero is with the Departamento de Ingenier\'ia El\'ectrica y de Computadoras (DIEC), Universidad Nacional del Sur, Bah\'ia Blanca, Argentina, with the Instituto de Investigaciones en Ingenier\'ia El\'ectrica ``Alfredo Desages'' (IIIE), CONICET-UNS, Bahia Blanca, Argentina, and with the Fermi National Accelerator Laboratory, Batavia, IL, USA.}%
\thanks{F. Alcalde Bessia is with the Instituto Balseiro, San Carlos de Bariloche, Argentina, and with the Instituto de Nanociencia y Nanotecnolog\'ia INN (CNEA-CONICET), San Carlos de Bariloche, Argentina.}%
\thanks{F. Chierchie is with the Departamento de Ingenier\'ia El\'ectrica y de Computadoras (DIEC), Universidad Nacional del Sur, Bah\'ia Blanca, Argentina, and with the Instituto de Investigaciones en Ingenier\'ia El\'ectrica ``Alfredo Desages'' (IIIE), CONICET-UNS, Bahia Blanca, Argentina.}%
\thanks{M. Sofo Haro is with the Universidad Nacional de C\'ordoba, Comisi\'on Nacional de Energ\'ia At\'omica (CNEA), and CONICET, C\'ordoba, Argentina.}}

\begin{document}

\maketitle

\begin{abstract}
Multiple Amplifier Sensing Charge Coupled Devices (MAS CCDs) reach sub-electron noise by measuring each pixel with several amplifiers along the serial register, but every amplifier adds an output channel. Time-multiplexing these channels onto a single output reduces the hardware, but in the standard readout the pixel time then grows with the number of amplifiers. This paper presents a readout technique in which each pixel is measured several times by a single amplifier and the measurements are added by analog dual-slope integrators placed next to the sensor. The multiplexer then serves each amplifier once per pixel, so the pixel time no longer depends on the number of amplifiers while the noise per pixel is the same as in the standard readout. The technique is demonstrated with a 16-amplifier MAS CCD read through a single output, and the final noise performance is compared with the standard operation.
\end{abstract}


\section{Introduction}
\label{sec:intro}
Charge-coupled devices (CCDs) with floating-gate output stages can measure the charge of a pixel many times without destroying it. Averaging $N_s$ independent measurements (samples) of a pixel reduces the readout noise from $\sigma_1$, the noise of a single measurement, to $\sigma_1/\sqrt{N_s}$. With enough measurements, the noise drops well below one electron and the number of electrons in each pixel can be counted exactly. The Skipper CCD exploits this by sampling every pixel $N_s$ times at a single amplifier~\cite{janesick1993,fernandezmoroni2012,tiffenberg2017}. The price is readout time, which grows linearly with $N_s$.

The Multiple Amplifier Sensing CCD (MAS CCD) removes this penalty by placing $N_a$ floating-gate amplifiers along the serial register~\cite{holland2023,botti2024}. The serial register is extended beyond the active region of the sensor, and consecutive amplifiers are separated by $N_p$ pixels. This architecture is shown on the left side of Fig.~\ref{fig:architecture}: the charge of each row of the active region is transferred into the serial register, which is extended beyond the active region (the bend in the figure is part of the same register), and moves along it, passing in turn by the $N_a$ amplifiers (Amp~1 to Amp~$N_a$). As the charge of a pixel moves through the register, each amplifier measures it once, and the $N_a$ measurements are combined offline to reach a noise of $\sigma_1/\sqrt{N_a}$, assuming that the effective noise is similar for all amplifiers. Because all amplifiers work in parallel, each on a different pixel, the sensor still delivers one pixel per serial shift, and the low noise comes at almost no cost in readout time.

The cost moves instead to the readout electronics. Every amplifier is an independent output channel that needs its own analog chain, vacuum feedthrough, and digitizer. For a single sensor with a few amplifiers this is manageable, but it does not scale to sensors with many outputs or to instruments with multiple MAS CCDs. A natural way to reduce the channel count is to place an analog dual-slope integrator (ADSI)~\cite{sofoharo2021} that processes the pixel samples of one amplifier. The ADSI outputs of all channels are then time-multiplexed (MUX in Fig.~\ref{fig:architecture}) onto a single line and digitized at the end of the chain, outside the dewar, by a single digitizer.

In the standard MAS readout, however, multiplexing increases the readout time. Each amplifier sees a different pixel after every serial shift, so consecutive measurements in a channel belong to different pixels and cannot be added in the analog domain. Every measurement must be routed through the multiplexer and digitized on its own. Each multiplexer slot adds a dead time $t_{\mathrm{mux}}$ and the multiplexer has to read the $N_a$ channels one after another after every shift. Let $t_s$ be the time of one measurement, including the charge transfers inside the floating-gate output stage and the two ADSI integration windows, $t_{\mathrm{mux}}$ the time to select and digitize one ADSI output, and $t_h$ the time of one serial shift. Then the time to read a full row of $N_x$ pixels in the serial register is
\begin{equation}
    t_{\mathrm{row}}^{\mathrm{std}} = \left[ N_x + N_p N_a \right] \left( t_s + N_a t_{\mathrm{mux}} + t_h \right) ,
    \label{eq:trow_std}
\end{equation}
where the term $N_pN_a$ accounts for the extra shifts needed for the last pixel of the row to pass through all the amplifiers. These extra shifts can be avoided with a continuous readout mode~\cite{botti2024spie}, in which the next row of the active region is transferred into the serial register as soon as its first $N_x$ pixels are empty, while the pixels of the previous row are still being measured in the output stage. The extra $N_pN_a$ shifts are then needed only once per image, and the time per row becomes
\begin{equation}
    t_{\mathrm{row}} = N_x \left( t_s + N_a t_{\mathrm{mux}} + t_h \right) .
    \label{eq:trow_cont}
\end{equation}
The average time per pixel is then
\begin{equation}
    \bar{t}_{\mathrm{pix}} = \frac{t_{\mathrm{row}}}{N_x} = t_s + N_a t_{\mathrm{mux}} + t_h .
    \label{eq:tpix_std}
\end{equation}
Even in this mode, the time per pixel grows with the number of amplifiers through the term $N_a t_{\mathrm{mux}}$, which cancels out the main advantage of the MAS CCD.

This work presents a readout technique that reduces this limitation as the number of channels increases. Each pixel is measured $N_a$ times by a single amplifier, and the ADSI in each channel adds these measurements before the multiplexer. The multiplexer then serves each channel once per pixel instead of once per measurement. All amplifiers operate in parallel on different pixels, so the noise per pixel is the same as in the standard MAS readout, while the multiplexer dead time per pixel no longer depends on $N_a$. The technique uses the same hardware as the standard MAS readout with a multiplexed output: in both cases the complete sensor is read through a single output line and a single digitizer. Only the clocking sequence of the sensor and the operation of the ADSI channels change, so that the pixel time no longer grows with the number of amplifiers.

The paper is organized as follows. Section~\ref{sec:technique} describes the readout architecture, the clocking sequence of the serial register, and the resulting pixel time. Section~\ref{sec:experiment} presents an experimental proof of concept, Section~\ref{sec:discussion} discusses the differences with the standard readout, and Section~\ref{sec:conclusions} summarizes the results.

\section{Readout technique}
\label{sec:technique}

\subsection{Architecture}
\begin{figure}[!t]
    \centering
    \includegraphics[width=\columnwidth]{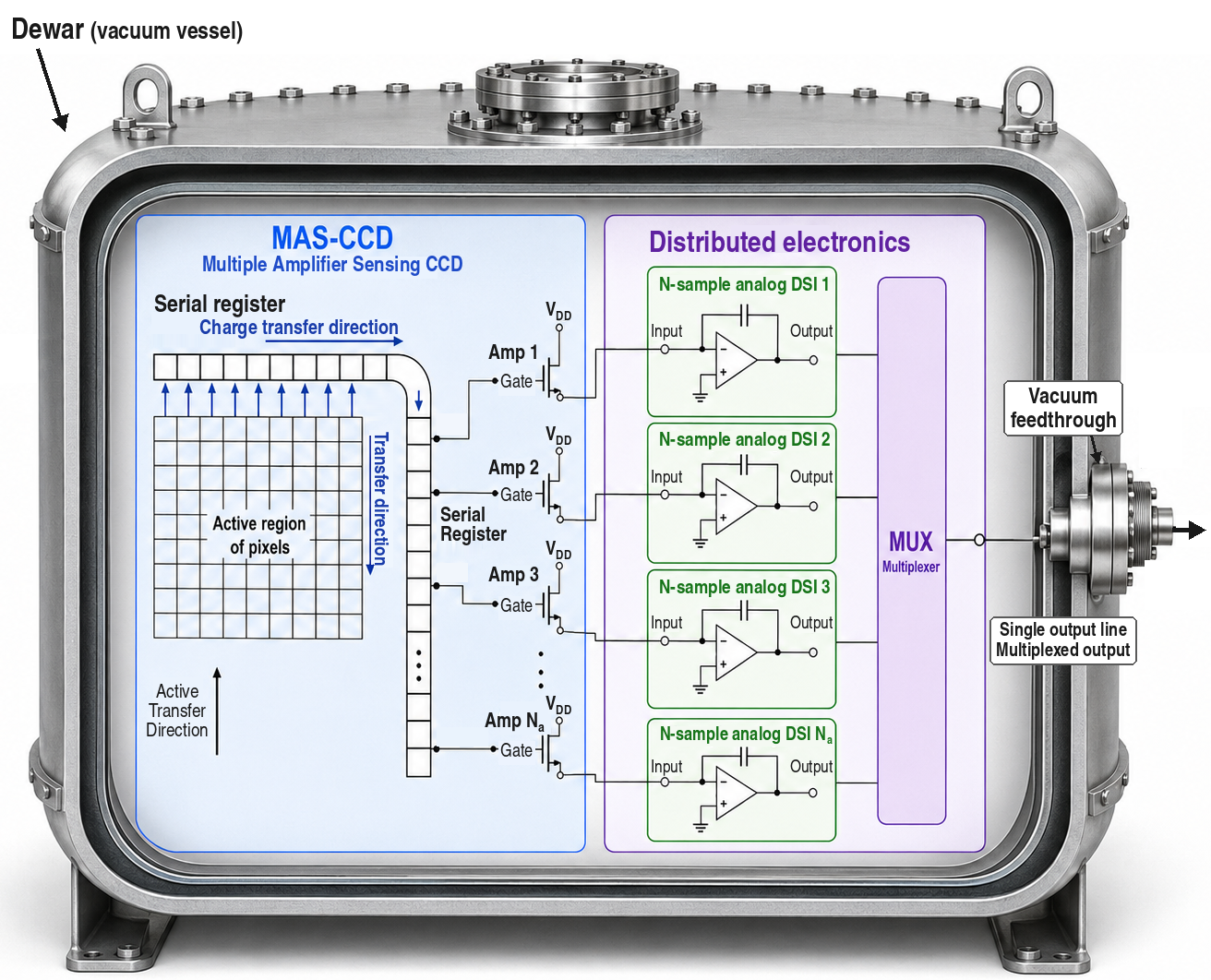}
    \caption{Readout architecture. Each amplifier of the MAS CCD drives an analog dual-slope integrator (ADSI), which adds the $N_s$ measurements of a pixel. For the technique presented here, $N_s = N_a$. A multiplexer sends the integrated values of all channels through a single output line. The circuit architecture inside a vacuum chamber illustrates the benefit of having a single line outputting the setup, which simplifies instrument construction.}
    \label{fig:architecture}
\end{figure}

The new technique uses the same architecture presented in Fig.~\ref{fig:architecture} and described in Section~\ref{sec:intro}. Each of the $N_a$ amplifiers of the MAS CCD drives its own ADSI channel. The ADSI processes each measurement by dual-slope integration: it integrates the reset (pedestal) level with one sign and the signal level with the opposite sign, so that the result is proportional to the charge in the sense node. If the integrator is not reset between measurements, the contributions of $N_s$ consecutive measurements of the same charge packet add up on the integration capacitor. The output of the ADSI is then proportional to the sum of the $N_s$ measurements, and a single conversion is enough to obtain their sum. An analog multiplexer selects the ADSI outputs one at a time and sends them through a single vacuum feedthrough to a single digitizer outside the dewar.

\subsection{Readout sequence}
To add measurements in the analog domain, all measurements stored in an integrator must come from the same pixel. In the standard MAS readout this is not the case, because the charge in front of each amplifier changes after every serial shift. The proposed sequence solves this by having each pixel measured $N_s$ times by a single amplifier, as in a Skipper CCD, instead of once by every amplifier. To keep the same noise as the standard MAS readout, the number of measurements per pixel is set to
\begin{equation}
    N_s = N_a ,
    \label{eq:ns}
\end{equation}
so each pixel still is measured $N_a$ independent times and the noise per pixel is
\begin{equation}
    \sigma_{\mathrm{pix}} = \frac{\sigma_1}{\sqrt{N_s}} = \frac{\sigma_1}{\sqrt{N_a}} .
    \label{eq:noise}
\end{equation}

\begin{figure}[!t]
    \centering
    \includegraphics[width=\columnwidth]{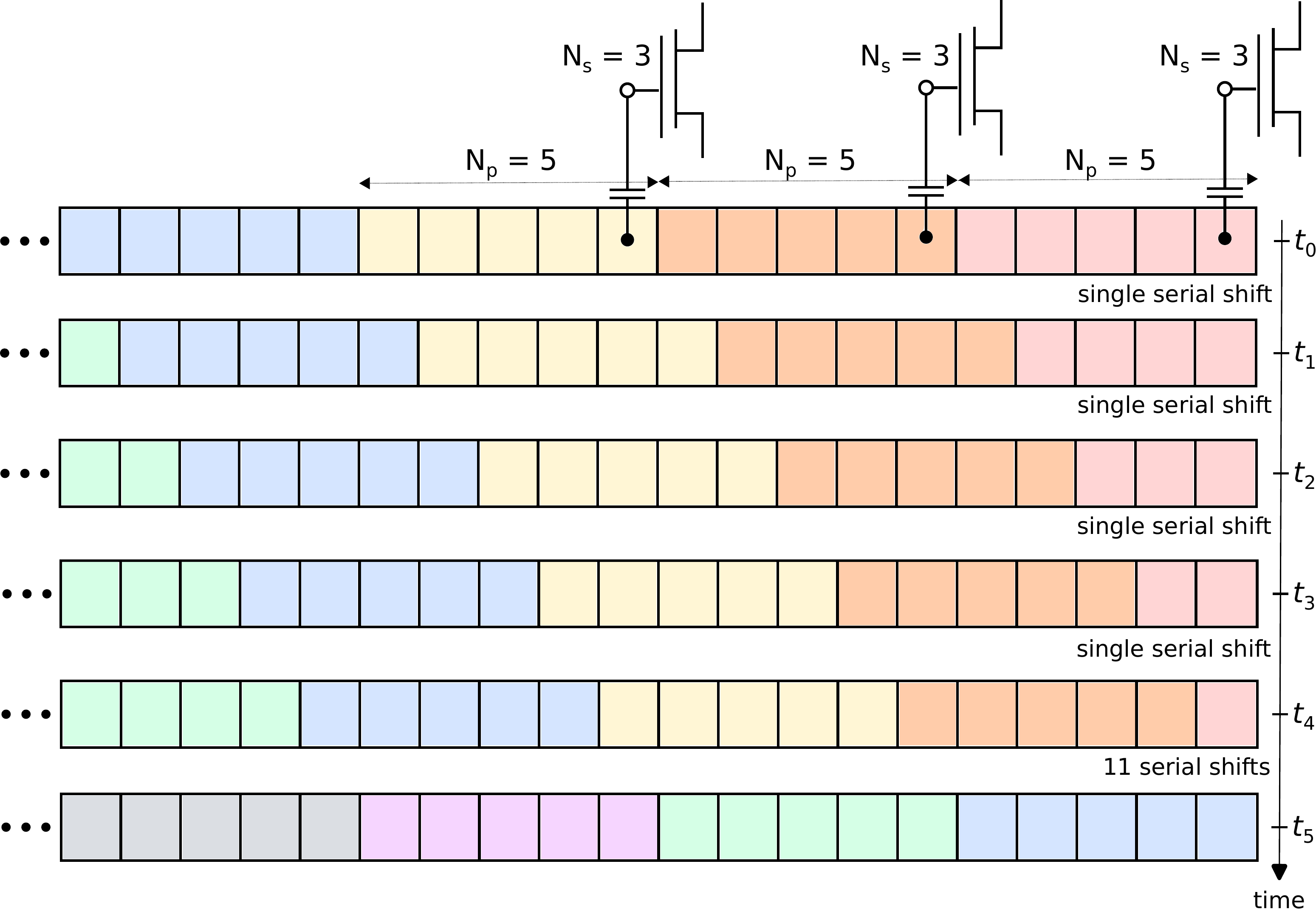}
    \caption{Readout sequence of the serial register for $N_a = 3$ amplifiers separated by $N_p = 5$ pixels, with $N_s = N_a = 3$ measurements per pixel. Each row is the state of the register at times $t_0$ to $t_5$ (top to bottom). Pixels of the same color are measured by the same amplifier. Between $t_0$ and $t_4$, all amplifiers measure their pixel in parallel and the register is shifted by one pixel. Between $t_4$ and $t_5$, $N_p(N_a-1)+1 = 11$ shifts bring a new set of pixels in front of the amplifiers.}
    \label{fig:sequence}
\end{figure}

Fig.~\ref{fig:sequence} shows the charge flow through an output stage of $N_a = 3$ amplifiers separated by $N_p = 5$ pixels. Each row shows the state of the serial register at a given time, and time increases from top to bottom. The colors only help to follow the charge across the register. The register is divided into segments of $N_p$ pixels, each ending at one amplifier, and each amplifier reads only the pixels of the segment in front of it, shown with the same color. The sequence has two phases:

\begin{enumerate}
    \item \emph{Measurement phase} ($t_0$ to $t_{N_p-1}$). At $t_0$, the last pixel of each segment is in the sense node of its amplifier. All amplifiers measure their pixel $N_s$ times at the same time, and each ADSI adds the $N_s$ measurements. The multiplexer then reads the $N_a$ integrated values one after another. After a single serial shift, the next pixel of each segment reaches its amplifier at $t_1$, and the process repeats. After $N_p - 1$ shifts ($t_4$ in Fig.~\ref{fig:sequence}), every amplifier has measured all $N_p$ pixels of its segment.
    \item \emph{Transfer phase} ($t_{N_p-1}$ to $t_{N_p}$). The register is shifted without measuring until a new set of unread segments is in front of the amplifiers. Each cycle reads $N_a$ segments, that is $N_a N_p$ pixels, and therefore needs $N_a N_p$ serial shifts in total. Since $N_p - 1$ of them were made during the measurement phase, the transfer phase needs
    \begin{equation}
        N_{\mathrm{tr}} = N_a N_p - (N_p - 1) = N_p (N_a - 1) + 1
        \label{eq:ntr}
    \end{equation}
    shifts, which gives the 11 shifts between $t_4$ and $t_5$ in Fig.~\ref{fig:sequence}. At $t_5$ the register is in the same configuration as at $t_0$, now with new pixels.
\end{enumerate}

The cycle repeats until the whole register has been read. In this readout, every pixel is measured by exactly one amplifier. The pixels that have already been measured are dumped once they pass the last amplifier.

\subsection{Pixel time}
The times $t_s$, $t_{\mathrm{mux}}$, and $t_h$ are those defined in Section~\ref{sec:intro}. In each step of the measurement phase, the amplifiers take $N_s$ measurements in parallel and the multiplexer then reads the $N_a$ channels, so one step takes
\begin{equation}
    t_{\mathrm{step}} = N_s t_s + N_a t_{\mathrm{mux}}
    \label{eq:tstep}
\end{equation}
and produces $N_a$ pixels. A full cycle has $N_p$ steps and $N_a N_p$ shifts and produces $N_a N_p$ pixels, so it takes
\begin{equation}
    T_{\mathrm{cycle}} = N_p \left( N_s t_s + N_a t_{\mathrm{mux}} \right) + N_a N_p t_h .
    \label{eq:tcycle}
\end{equation}
We assume that the time to read a row of $N_x$ pixels is that of the number of cycles needed to cover the width of the sensor,
\begin{equation}
    t_{\mathrm{row}} = N_{\mathrm{cycles}} \, T_{\mathrm{cycle}} ,
    \label{eq:trow_new}
\end{equation}
where $N_{\mathrm{cycles}} = N_x / (N_a N_p)$, taking $N_x$ as a multiple of $N_a N_p$.
The average time per pixel is therefore
\begin{equation}
    \bar{t}_{\mathrm{pix}} = \frac{T_{\mathrm{cycle}}}{N_a N_p} = \frac{N_s}{N_a} t_s + t_{\mathrm{mux}} + t_h ,
    \label{eq:tpix_general}
\end{equation}
which, with the choice $N_s = N_a$ of~\eqref{eq:ns}, becomes
\begin{equation}
    \bar{t}_{\mathrm{pix}} = t_s + t_{\mathrm{mux}} + t_h .
    \label{eq:tpix}
\end{equation}
The multiplexer contributes a single slot per pixel, independent of the number of amplifiers, and only one digitization per pixel is needed. In contrast, the standard MAS readout in~\eqref{eq:tpix_std} spends $N_a$ multiplexer slots per pixel for the same noise.

\section{Experimental proof of concept}
\label{sec:experiment}

The technique was tested with a MAS CCD with $N_a = 16$ amplifiers separated by $N_p = 15$ pixels, similar to the one used in~\cite{botti2024}. The ADSI channels and the multiplexer were implemented with a 16-channel version of the MIDNA ASIC~\cite{alcaldebessia2023}, which includes an analog multiplexer after its ADSI channels. Therefore, the 16 amplifiers were read through a single output line. Following~\eqref{eq:ns}, each pixel was measured $N_s = N_a = 16$ times by a single amplifier, and the ADSI added the 16 measurements before the multiplexer.

\begin{figure}[!t]
    \centering
    \includegraphics[width=\columnwidth]{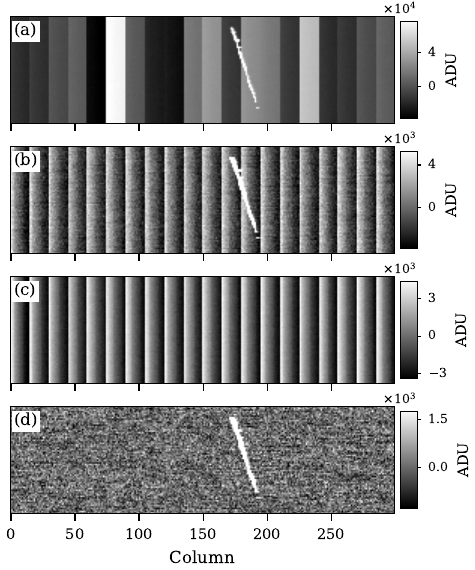}
    \caption{Region of an image acquired with a 16-amplifier MAS CCD ($N_a = 16$, $N_p = 15$, $N_s = 16$) read through a single output line. (a)~Image after averaging the $N_s$ samples of each pixel and rearranging the pixels into their positions in the sensor; each vertical band of 15 columns is read by one amplifier. (b)~Image (a) after removing a per-row offset of each amplifier. (c)~Median of a set of images acquired under the same conditions, not including image (a), showing the baseline pattern produced by the readout cycle. (d)~Image (b) after subtracting the median image. All panels show the same region of 180 rows (rows 120 to 300) and 300 columns, each with its own linear color scale.}
    \label{fig:images}
\end{figure}

Fig.~\ref{fig:images} shows a region of 180 rows and 300 columns of an image acquired with this technique. Fig.~\ref{fig:images}(a) shows the image after the $N_s$ samples of each pixel have been averaged and the pixels have been rearranged into their positions in the sensor. Each vertical band, $N_p = 15$ columns wide, contains the pixels read by one amplifier during one cycle of the readout sequence, so each amplifier samples a different region of the detector. The bands have clearly different levels because each amplifier has its own baseline, and in general its own gain. This shows that, with this technique, the amplifiers must be calibrated individually before the image can be used, as discussed in Section~\ref{sec:discussion}. Fig.~\ref{fig:images}(b) shows the same image after a per-row offset of each amplifier has been removed. The track of an ionizing particle that crossed the sensor during the acquisition is visible in all the images.

Inside each band, the baseline changes from column to column. This variation is caused by the readout cycle itself: each column of a band is read at a fixed position within the sequence of measurements and transfers of Fig.~\ref{fig:sequence}, so its baseline is shifted by the same amount in every row and in every image. It can therefore be measured with the median of a set of images acquired under the same conditions, as is commonly done to remove baseline variations in CCDs~\cite{janesick2001}, and subtracted. Fig.~\ref{fig:images}(c) shows the resulting median image. The per-row offset removed in (b) corrects for slow baseline drifts. %
Fig.~\ref{fig:images}(d) shows the corrected image, where the structure associated with the readout cycle is no longer visible and the particle track is preserved.

\begin{figure}[!t]
    \centering
    \includegraphics[width=\columnwidth]{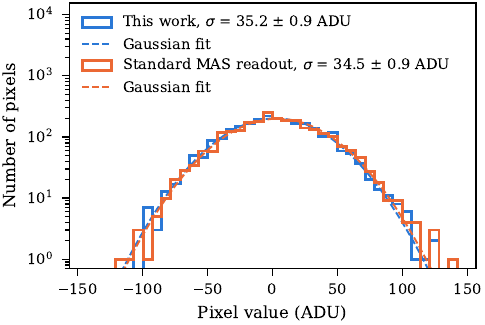}
    \caption{Distribution of pixel values in a region of $50\times 50$ pixels with no tracks, for the proposed technique with $N_s = 16$ samples per pixel (blue), and for the standard MAS readout (red) with $N_s = 1$ samples per pixel in each of the $N_a = 16$ amplifiers, averaged offline. The values of the proposed technique are divided by $N_s$ to express both distributions as the average of 16 measurements per pixel. The legend gives the robust standard deviation of each distribution, with its statistical error estimated by bootstrap resampling of the pixels. The dashed lines are Gaussian fits to the histograms, which show that both distributions follow the Gaussian shape expected from the readout noise.}
    \label{fig:histogram}
\end{figure}

To verify that the technique and the processing do not add noise to the pixel values, the corrected image is compared with an image acquired with the standard MAS readout. Fig.~\ref{fig:histogram} compares the distribution of pixel values in a region of $50\times 50$ pixels with no tracks (rows and columns 250 to 299 of the image of Fig.~\ref{fig:images}) with the same region of an image of the same sensor acquired with the standard MAS readout, in which each of the $N_a = 16$ amplifiers measures the pixel once ($N_s = 1$) and the $N_a$ measurements are averaged offline. Since the ADSI output is the sum of the $N_s$ measurements, the values of the proposed technique are divided by $N_s$, so that both images are the average of 16 measurements per pixel. The two distributions have the same width, with a standard deviation of $35.2 \pm 0.9$ analog-to-digital units (ADU) for the proposed technique and $34.5 \pm 0.9$~ADU for the standard readout, which confirms that the proposed technique keeps the noise of the standard MAS readout while reading all the amplifiers through a single output. The distributions also show good agreement with Gaussian fits, which confirms the expected statistical behaviour of the readout noise of the output amplifiers of the sensor. 

\section{Discussion}
\label{sec:discussion}

Time-multiplexing the output video signals simplifies the instrumentation of a MAS CCD, since all the amplifiers are read through a single output line and a single readout chain. The standard MAS readout can also be operated in this way, with the same hardware, but its pixel time grows with the number of amplifiers, as shown in~\eqref{eq:tpix_std}, which may be prohibitive for sensors with many amplifiers. The technique presented here keeps the single output and the same hardware, while its pixel time, expressed in  ~\eqref{eq:tpix}, does not depend on $N_a$.

One drawback of the proposed technique is that each amplifier must be calibrated individually. Every region of the image is measured by a single amplifier, as shown in Fig.~\ref{fig:images}(a), so the baseline and the gain of each amplifier must be determined and corrected separately, and any residual error appears in the image as bands $N_p$ columns wide. In the standard readout, instead, every pixel is measured by all the amplifiers, so the calibration can be done on the combined image as a single effective amplifier, which saves processing effort.

The baseline behaves differently as well. In the standard readout, every pixel goes through the same sequence of operations, so the baseline variations are mainly produced by the clocks that move the charge in the active region, and they appear at the beginning of each row of the output image. In the proposed technique, the baseline depends on the position of each column within the readout cycle, as shown in Fig.~\ref{fig:images}(c). This pattern is stable, so it is removed by subtracting a median image acquired with the same readout configuration, after removing a per-row offset of each amplifier. As shown in Section~\ref{sec:experiment}, this correction does not degrade the noise of the image. Previous experience with CCDs operated with non-destructive readout has shown a stable baseline even under more aggressive changes of the readout sequence: in~\cite{chierchie2021}, the baseline calibration remained stable for several weeks while the readout mode was changed on the fly during readout.

Another feature of the technique is the analog gain provided by the ADSI. Since each channel adds $N_s$ measurements before the multiplexer, the signal at the input of the analog-to-digital converter (ADC) is $N_s$ times larger than a single measurement, while the noise added by the digitizing chain does not change. The contribution of the ADC and of the output line to the pixel noise is therefore reduced, which relaxes the requirements of the digitizing chain. As a trade-off, the larger signal reduces the dynamic range, which may limit the maximum charge that can be measured in a pixel. In addition, the number of digitizations per pixel is reduced by a factor $N_a$, and so is the data rate at the output of the sensor, since the measurements of the $N_a$ amplifiers are combined in the analog domain. This makes the technique attractive for the remote operation of these sensors with limited processing hardware or limited communication bandwidth, as in space missions.

A sample-and-hold (SH) stage after each ADSI channel would further relax the requirements of the readout electronics in both operation modes. In the standard readout, the SH holds the integrated values of all the channels so that they are digitized while the ADSI channels process the next pixel. The multiplexing time is then hidden behind the pixel processing, but charging the SH adds a time $t_{\mathrm{SH}}$ to each pixel, so the pixel time becomes $\bar{t}_{\mathrm{pix}} = t_s + t_{\mathrm{SH}} + t_h$, similar to~\eqref{eq:tpix} for the proposed technique without SH. In this case, the $N_a$ values of each pixel must be digitized within one pixel time, so each conversion must take at most
\begin{equation}
    t_{\mathrm{ADC}} \le \frac{\bar{t}_{\mathrm{pix}}}{N_a} .
    \label{eq:tadc_std}
\end{equation}
With the proposed technique, each channel delivers one integrated value every $N_a$ pixel times, after its $N_s = N_a$ measurements. With a SH, the $N_a$ values held at the end of each period of $N_a$ pixels are digitized during the next period, so
\begin{equation}
    t_{\mathrm{ADC}} \le \bar{t}_{\mathrm{pix}} ,
    \label{eq:tadc}
\end{equation}
that is, the time available for each conversion equals the pixel time, $N_a$ times longer than in~\eqref{eq:tadc_std}. The use of the SH in the new technique therefore allows the use of slower, lower-power ADCs without increasing the pixel time.

\section{Conclusions}
\label{sec:conclusions}

This paper presented a readout technique that eliminates the multiplexing time overhead that grows with the number of amplifiers in MAS CCDs. Each pixel is measured $N_a$ times by one amplifier, and the measurements are summed before the multiplexer. Thus, each amplifier is multiplexed only once per pixel, rather than once per measurement, while maintaining the same noise performance as the standard MAS readout. The technique was demonstrated with a 16-amplifier MAS CCD and a 16-channel MIDNA ASIC read through a single output line. After subtracting the baseline pattern produced by the readout cycle, the image reached the expected noise. The main cost of the technique is that each amplifier must be calibrated individually, since every region of the image is read by a different amplifier, while the standard readout can be calibrated on the combined image. The technique reduces the number of output channels, feedthroughs, and digitizers per sensor, which makes MAS CCDs easier to scale to large focal planes.

\section*{Acknowledgment}
The MAS-CCD was developed as a collaborative endeavor between Lawrence Berkeley National Laboratory and Fermi National Accelerator Laboratory. Funding for the design and fabrication of the MAS device described in this work came from a combination of sources, including the DOE Quantum Information Science (QIS) initiative, the DOE Early Career Research Program, and the Laboratory Directed Research and Development Program at Fermi National Accelerator Laboratory under Contract No. DE-AC02-07CH11359. This research has been partially supported by Guillermo Fernandez Moroni's DOE Early Career Research Program, the Heising-Simons Foundation (Grant No. 2023-4611), and by a Provost's Global
Faculty Award (PGFA) from the University of Chicago. This material is also based upon work supported by the U.S. Department of Energy, Office of Science, Offices of High Energy Physics and Basic Energy Sciences, as part of the Co-design and Heterogeneous Integration in Microelectronics for Extreme Environments (CHIME) Microelectronics Science Research Center (MSRC) (DOE Lab Announcement No. LAB 24-3320). This manuscript has been authored by Fermi Forward Discovery Group, LLC under Contract No. 89243024CSC000002 with the U.S. Department of Energy, Office of Science, Office of High Energy Physics. 

\bibliographystyle{IEEEtran}
\bibliography{references}

\begin{thebibliography}{10}
\providecommand{\url}[1]{#1}
\csname url@samestyle\endcsname
\providecommand{\newblock}{\relax}
\providecommand{\bibinfo}[2]{#2}
\providecommand{\BIBentrySTDinterwordspacing}{\spaceskip=0pt\relax}
\providecommand{\BIBentryALTinterwordstretchfactor}{4}
\providecommand{\BIBentryALTinterwordspacing}{\spaceskip=\fontdimen2\font plus
\BIBentryALTinterwordstretchfactor\fontdimen3\font minus
  \fontdimen4\font\relax}
\providecommand{\BIBforeignlanguage}[2]{{%
\expandafter\ifx\csname l@#1\endcsname\relax
\typeout{** WARNING: IEEEtran.bst: No hyphenation pattern has been}%
\typeout{** loaded for the language `#1'. Using the pattern for}%
\typeout{** the default language instead.}%
\else
\language=\csname l@#1\endcsname
\fi
#2}}
\providecommand{\BIBdecl}{\relax}
\BIBdecl

\bibitem{janesick1993}
J.~R. Janesick, ``Ultra low-noise charge coupled device,'' U.S. Patent
  5\,250\,824, 1993.

\bibitem{fernandezmoroni2012}
G.~Fernandez~Moroni, J.~Estrada, G.~Cancelo, S.~E. Holland, E.~E. Paolini, and
  H.~T. Diehl, ``Sub-electron readout noise in a {Skipper CCD} fabricated on
  high resistivity silicon,'' \emph{Exp. Astron.}, vol.~34, no.~1, pp. 43--64,
  2012.

\bibitem{tiffenberg2017}
J.~Tiffenberg, M.~Sofo-Haro, A.~Drlica-Wagner, R.~Essig, Y.~Guardincerri,
  S.~Holland, T.~Volansky, and T.-T. Yu, ``Single-electron and single-photon
  sensitivity with a silicon {Skipper} {CCD},'' \emph{Phys. Rev. Lett.}, vol.
  119, p. 131802, 2017.

\bibitem{holland2023}
S.~E. Holland, ``Fully depleted charge-coupled device design and technology
  development,'' \emph{Astron. Nachr.}, vol. 344, no. 8-9, p. e20230072, 2023.

\bibitem{botti2024}
A.~M. Botti, B.~A. Cervantes-Vergara, C.~R. Chavez, F.~Chierchie,
  A.~Drlica-Wagner, J.~Estrada, G.~Fernandez~Moroni, S.~E. Holland, B.~J.
  Irigoyen~Gimenez, A.~J. Lapi, E.~Marrufo~Villalpando, M.~Sofo~Haro,
  J.~Tiffenberg, and S.~Uemura, ``Single-quantum measurement with a
  multiple-amplifier sensing charge-coupled device,'' \emph{IEEE Trans.
  Electron Devices}, vol.~71, no.~6, p. 3732, 2024.

\bibitem{sofoharo2021}
M.~Sofo~Haro, C.~Chavez, J.~Lipovetzky, F.~Alcalde~Bessia, G.~Cancelo,
  F.~Chierchie, J.~Estrada, G.~Fernandez~Moroni, L.~Stefanazzi, J.~Tiffenberg,
  and S.~Uemura, ``Analog pile-up circuit technique using a single capacitor
  for the readout of {Skipper-CCD} detectors,'' \emph{J. Instrum.}, vol.~16,
  no.~11, p. P11012, 2021.

\bibitem{botti2024spie}
A.~M. Botti, B.~A. Cervantes-Vergara, C.~R. Chavez, F.~Chierchie,
  A.~Drlica-Wagner, J.~Estrada, G.~Fernandez~Moroni, S.~E. Holland, B.~J.
  Irigoyen~Gimenez, A.~J. Lapi, E.~Marrufo~Villalpando, M.~Sofo~Haro,
  J.~Tiffenberg, S.~Uemura, K.~Lin, A.~Karcher, J.~Guy, and P.~E. Nugent,
  ``Readout optimization of multi-amplifier sensing charge-coupled devices for
  single-quantum measurement,'' in \emph{X-Ray, Optical, and Infrared Detectors
  for Astronomy XI}, ser. Proc. SPIE, vol. 13103, 2024, p. 1310311.

\bibitem{alcaldebessia2023}
F.~Alcalde~Bessia, T.~England, H.~Sun, L.~Stefanazzi, D.~Braga, M.~Sofo~Haro,
  S.~Li, J.~Estrada, and F.~Fahim, ``A sub-electron-noise multi-channel
  cryogenic {Skipper-CCD} readout {ASIC},'' \emph{IEEE Trans. Circuits Syst. I,
  Reg. Papers}, vol.~70, no.~6, 2023.

\bibitem{janesick2001}
J.~R. Janesick, \emph{Scientific Charge-Coupled Devices}.\hskip 1em plus 0.5em
  minus 0.4em\relax Bellingham, WA, USA: SPIE Press, 2001.

\bibitem{chierchie2021}
F.~Chierchie, G.~Fernandez~Moroni, L.~Stefanazzi, E.~Paolini, J.~Tiffenberg,
  J.~Estrada, G.~Cancelo, and S.~Uemura, ``Smart readout of nondestructive
  image sensors with single photon-electron sensitivity,'' \emph{Phys. Rev.
  Lett.}, vol. 127, no.~24, p. 241101, 2021.

\end{thebibliography}

\end{document}